\documentclass[acmlarge,nonacm,authorversion]{acmart}
\usepackage{multirow}

\usepackage{version}
\excludeversion{submittedversion}% anonymized text
\includeversion{fullversion}% full names for final version

\AtBeginDocument{%
  }

\setcopyright{acmlicensed}
\copyrightyear{2018}
\acmYear{2018}
\acmDOI{XXXXXXX.XXXXXXX}

\acmJournal{DTRAP}
\acmVolume{00}
\acmNumber{0}
\acmArticle{}
\acmMonth{0}

\begin{document}

\title[Historical Evaluation of Main Memory Acquisition]{A Historical Evaluation of Main Memory Acquisition across Two Generations of Hardware and Software}
\titlenote{An extensively revised version of this manuscript entitled ``Atomicity and Integrity of Main Memory Acquisition: A Longitudinal Evaluation across Several Generations of Hardware and Software'' was accepted for publication at the Digital Forensics Conference Europe 2027 held Tuesday, 30th March through Friday, 2nd April 2027 in Edinburgh, Scotland.}

\author{Florian Ramming}
\email{florian.ramming@fau.de}
\orcid{0009-0007-9409-961X}
\affiliation{%
  \institution{Friedrich-Alexander-Universit\"at Erlangen-N\"urnberg (FAU)}
  \city{Erlangen}
  \state{Bavaria}
  \country{Germany}
}

\author{Victor V\"olzow}
\email{victor.voelzow@hoems.hessen.de}
\orcid{0009-0006-3250-0984}
\affiliation{%
  \institution{Hessische Hochschule f\"ur \"offentliches Management und Sicherheit}
  \city{Wiesbaden}
  \state{Hessen}
  \country{Germany}
}

\author{Felix Freiling}
\email{felix.freiling@fau.de}
\orcid{0000-0002-8279-8401}
\affiliation{%
  \institution{Friedrich-Alexander-Universit\"at Erlangen-N\"urnberg (FAU)}
  \city{Erlangen}
  \state{Bavaria}
  \country{Germany}
}

\begin{abstract}
The acquisition of volatile main memory on desktop or server systems is a standard procedure in the context of digital forensics and threat hunting. In 2016, Gruhn and Freiling evaluated popular acquisition methods (cold boot, virtualization, DMA, kernel-level acquisition software) with respect to the quality criteria of atomicity and integrity on hardware (DDR3 RAM) and software (Windows 7) that entered the market around 2010. We replicate the original study and compare the results with experiments performed on the generation of hardware (DDR4 RAM) and software (Windows 10) introduced five years later. While focusing on kernel-level acquisition software, we show that improved hardware seems to influence the criteria in a positive way, while the newer version of Windows seem to have a negative effect. We also show that some kernel-level tools were able to substantially improve their metrics while some showed considerably worse results. We discuss possible reasons for these developments and their relevance for memory acquisition with Windows 11 that uses virtualization-based security by default.
\end{abstract}

%%
%% The code below is generated by the tool at http://dl.acm.org/ccs.cfm.
%% Please copy and paste the code instead of the example below.
%%


%%
%% Keywords. The author(s) should pick words that accurately describe
%% the work being presented. Separate the keywords with commas.

%\received{20 February 2007}
%\received[revised]{12 March 2009}
%\received[accepted]{5 June 2009}

%%
%% This command processes the author and affiliation and title
%% information and builds the first part of the formatted document.
\maketitle

\section{Introduction}
The forensic acquisition and analysis of main memory has become an indispensable tool in cases where full-disk encryption is used and volatile artifacts stored only in RAM are important (e.g., network connections, privacy browsing sessions, keys, etc). The acquisition of main memory can be performed in different ways. 

\begin{fullversion}
If the target system is running as a virtual machine, an instantaneous copy of memory can often be acquired through the hypervisor.
\end{fullversion} 
For bare-metal systems the most convenient solution is%
\begin{fullversion}
, however,
\end{fullversion} 
to use specialized software tools that run concurrently to normal system operation. While being convenient, it is well-known that software-based memory acquisition regularly suffers from page smearing \citep{DBLP:journals/di/CaseR17} that may negatively influence later analysis. Other acquisition methods, like DMA \citep{Becher:2005:FW} or cold boot attacks \citep{DBLP:journals/cacm/HaldermanSHCPCFAF09} have other advantages and disadvantages.

\begin{fullversion}
    
From a forensic point of view, regulation often demands to use the ``best'' tool for a task. Given the wide variety of acquisition methods for memory acquisition, for many years, it has been unclear how to compare them fairly. An important aspect in this field is the \emph{quality} of the resulting memory dump. \citet{DBLP:journals/di/VomelF12} defined two quality criteria targeting the two main aspects of good memory acquisition: Briefly spoken, while \emph{atomicity} aims to capture the (negative) effects of concurrency, \emph{integrity} aims at quantifying the (undesired) changes made by the acquisition method itself. (A more detailed discussion of these and other quality metrics follows in Section~\ref{sec:history}.)

Although these two criteria are now largely accepted, they have been criticized to be very abstract \citep{DBLP:journals/tissec/PaganiFB19} and hard to evaluate because their formal definitions rely on changes made to memory by individual concurrent processes. Consequently, evaluations that have attempted to measure these criteria precisely have used full-system emulation \citep{DBLP:journals/di/VomelS13,DBLP:journals/corr/abs-2503-15065}. This however does not work for non-software-based acquisition methods like cold-boot, DMA or methods based on virtualization. 

\end{fullversion}

\citet{DBLP:journals/di/GruhnF16} presented the first approach to evaluate 
\begin{submittedversion}%
the quality of memory acquisition techniques    
\end{submittedversion}%
\begin{fullversion}%
atomicity and integrity     
\end{fullversion}%
in a black-box fashion, i.e., without system instrumentation. Their approach was to write well-defined dynamic patterns of incrementing counters into memory and to estimate atomicity and integrity by looking at the patterns found in the memory snapshot. Their evaluation, performed under Windows 7, is rather comprehensive and allows to compare software- and hardware-based approaches. Their measurements confirm that instantaneous methods like cold-boot offer near to optimal atomicity and integrity, while DMA-based methods performed worst. Software-based approaches ended up in-between, not optimal but also not really bad. However, the quality of the resulting dump depended very much on the specific tool that was used.

Since 2016, computing has seen many advances in storage hardware (e.g., DDR3/DDR4 memory, NVMe storage) and operating systems (multiple revisions of Windows). Moreover, software tools for memory acquisition have also evolved. Usually, one would expect that all these advances must have a positive effect on the quality of memory acquisition. 

\begin{fullversion}
\subsection{Contributions}
\end{fullversion}

\begin{submittedversion}

\smallskip
\noindent\textbf{Contributions.}
\end{submittedversion}
In this paper, we investigate the question of how the fidelity of snapshots made by software-based acquisition methods has evolved over the years. We approach this question by systematically revisiting and extending the approach of \citet{DBLP:journals/di/GruhnF16} and examining how hardware and software developments influence the atomicity and integrity of kernel-level memory dumps across technological innovations. We chose the evaluation metrics of \citet{DBLP:journals/di/GruhnF16} mainly because of their simplicity and in full awareness that they are only a rather coarse approximation of original atomicity and integrity as defined by \citet{DBLP:journals/di/VomelF12} (see Section~\ref{sec:history} for details). Unlike \citet{DBLP:journals/di/GruhnF16}, who also evaluated techniques like cold-boot and DMA, we focus solely on the important class of software-based memory acquisition tools for the Windows operating system. Despite our focus on \citet{DBLP:journals/di/GruhnF16}, this paper is not a pure replication study because the correct hardware setup of 2016 cannot be fully replicated. Instead we re-instantiate the hardware/software environment of 2016 as closely as possible (characterized by DDR3 RAM and Windows 7), retake measurements and compare them with measurements from the ``next generation'' hardware and software (characterized by DDR4 RAM and Windows 10) introduced to the market 
\begin{fullversion}
approximately five years later.
\end{fullversion}
\begin{submittedversion}
approximately five years later (details on the experimental setup are described in Section~\ref{sec:methodology}).   
\end{submittedversion}

Overall, we consider three different factors that may have influenced the quality of memory dumps: newer hardware (mainly the switch from DDR3 to DDR4 RAM), newer versions of operating systems (Windows 10 instead of Windows 7), and newer versions of acquisition %
\begin{fullversion}
tools.    
\end{fullversion}
\begin{submittedversion}
tools (presented in Sections~\ref{sec:hardware}, \ref{sec:os} and \ref{sec:tools}, respecively).
\end{submittedversion}
We empirically observe that some things improve, but rather surprisingly, the overall quality of memory dumps has deteriorated. Among others, we contribute the following main insights:
\begin{itemize}

\item Fast peripheral interfaces have contributed significantly to snapshot quality because they simply speed up the acquisition process (USB 2.0 vs. NVMe).
    
\item We identify divergent trends. While hardware improvements uniformly reduce atomicity and integrity deltas, switching from Windows 7 to 10 increases them. We provide evidence-based explanations.

\item We identified that updated versions of tested open-source memory acquisition tools performed better than the updated version of tested closed-source tools.

\end{itemize}

We deliberately decided not to include Windows 11 in this historical review because of its default use of virtualization-based security (VBS). VBS utilizes a hypervisor (Hyper-V) to divide the operating system into multiple virtual guests for improved security. In consequence, any software tool running within Windows 11 will have access to (and therefore capture) the physical memory of the guest instead of the actual, complete physical memory of the host like it did on Windows 10 or 7 before \citep{ERNW}. So VBS raises new conceptual questions about the definition of a \emph{complete} snapshot and how its fidelity could be evaluated and compared to previous results. So any comparison between these two environments and their resulting snapshots seem unfair due to these architectural differences. 

Since we exclude Windows 11, we also do not investigate the effects of DDR5-based hardware, since historically it was not used together with Windows 7 or 10 and would therefore introduce a lack of realism to our experiments. We also limited the available main memory to 4 GB instead of using 16 GB or more since older Windows versions simply did not require these amounts of memory. Still, the hardware and software architectures investigated here are in broad operation today and so our historical view also has implications for current memory acquisition practices.

So despite our study taking a historical viewpoint, it shows that two conflicting trends have emerged: While modern bare-metal hardware on its own has a net positive effect on snapshot quality, that benefit can be neutralized by inefficient operating systems and tools which do not utilize the underlying increase in base performance.

\begin{fullversion}
    
\subsection{Paper Outlook}

Section~\ref{sec:history} reviews the historical development of memory acquisition evaluation. Section~\ref{sec:methodology} details our experimental methodology, including payload design, hardware/OS/tool configurations, and the statistical approach. Sections~\ref{sec:hardware}, \ref{sec:os} and \ref{sec:tools} present results regarding the effect of newer hardware, OS revisions, and advancements of software-based acquisition tools. Section~\ref{sec:pasttenyears} discusses the implications of our findings and the limitations of delta-based metrics. Section~\ref{sec:conclusions} concludes with actionable recommendations and identifies potential for future research.

\end{fullversion}

\section{A Brief History of Memory Acquisition Evaluation}
\label{sec:history}

\subsection{Quality Criteria for Memory Dumps}
\label{sec:history:metrics}

Due to the volatile nature of main memory, defining precise and measurable quality criteria for corresponding snapshots has proven to be an ongoing research effort over almost twenty years. Starting in 2007, \citet{DBLP:journals/di/Schatz07} stipulated that snapshots should be exact copies of main memory (fidelity), be robust against anti-forensics (reliability) and must be obtainable on every system (availability). 

In 2012, \citet{DBLP:journals/di/VomelF12} formalized these ideas using concepts from distributed systems like cuts and space-time diagrams. They first introduced the metric of atomicity, meaning a snapshot should not contain data that cannot be explained by other, causally related data in the snapshots. Second, a snapshot satisfies the criterion of integrity if no changes occurred in main memory between starting the capture process and actually acquiring the data.

\citet{DBLP:journals/di/GruhnF16} transformed these concepts into measurable variables, making it possible to evaluate real snapshots with respect to atomicity and integrity. They accomplished this by injecting a custom payload into main memory, allowing an acquisition tool to capture it, and subsequently analyzing the payload inside the snapshot to make certain inferences about the snapshot quality. 

Following the demand for more ``permissive'' quality criteria by \citet{DBLP:journals/tissec/PaganiFB19}, \citet{DBLP:journals/corr/abs-2505-15921} refined the concepts of atomicity and integrity and formalized inconsistencies as one possible form of ``time consistent'' metrics as suggested by \citet{DBLP:journals/tissec/PaganiFB19}.

 % Also mention refined definitions of atomicity and integrity by \citet{DBLP:journals/corr/abs-2505-15921} %

\subsection{Previous Evaluation Studies}
\label{sec:history:evaluation:studies}

To the best of our knowledge, there have been only two previous studies that have tried to quantify the quality of memory dumps with respect to atomicity and integrity: \citet{DBLP:journals/di/VomelS13} used the full system emulator Bochs to track individual memory accesses. They evaluated win32dd, WinPmem and mdd on a Windows XP guest system while varying main memory between 512 and 2048 MiB. More than a decade later, \citet{DBLP:journals/corr/abs-2503-15065} employed the record-replay infrastructure PANDA \citep{DBLP:conf/acsac/Dolan-GavittHHL15} (which is based on QEMU) to track all write operations within the kernel. In contrast to \citet{DBLP:journals/di/VomelS13}, \citet{DBLP:journals/corr/abs-2503-15065} focus on specific types of inconsistencies in kernel data structures within snapshots, which unfortunately renders these results incomparable to previous measurements. 

Other related work has focused on the probability that inconsistencies arise in memory dumps when software-acquisition tools are used. For example, \citet{DBLP:journals/tissec/OttmannBF24} confirmed a state of ``overwhelming inconsistency'' by creating and analyzing a corpus of 360 memory dumps of a running Linux system, a result that was later also observed for Windows \citep{DBLP:journals/dtrap/RzepkaOFB24}. These works extend the approach of \citet{DBLP:journals/di/GruhnF16} in that they use more complex memory patterns to detect causal inconsistencies in memory dumps. Therefore, these measurements are also incomparable to previous works.

A totally different evaluation approach was taken by \citet{DBLP:journals/di/RzepkaOSFB25} who skipped the quality evaluation of memory dumps and instead looked directly at the analysis results of memory forensics tools when applied within concrete investigative scenarios. For example, it was shown that the memory acquisition tool used has a direct effect on the probability whether a running process could be found in a memory dump using Volatility. While this approach highlights the importance of the \emph{usefulness} of a memory dump in an investigation, the comparison results of memory acquisition tools are necessarily bound to the investigative scenario. So they, too, cannot be compared to the other published evaluations.

\subsection{Atomicity and Integrity Deltas}
\label{sec:history:deltas}

Regarding atomicity, \citet{DBLP:journals/di/GruhnF16} argued that a snapshot becomes less atomic the more time it takes to create it. This time span should therefore approximate the amount of causal inconsistencies in the snapshot without identifying them directly. To measure the time it takes to create a snapshot, \citet{DBLP:journals/di/GruhnF16} divided a 512 MiB section of main memory into 4096 byte elements containing a counter. A payload script iterated over these in a loop and incremented them by one in sequence, effectively creating a logical clock per element. After an acquisition tool acquired this dynamic structure, a custom script extracted all counters from the snapshot and looked for the smallest and largest value. The difference between these two was defined as the \emph{atomicity delta}, signifying the logical time it takes to capture the whole payload and thereby approximating atomicity.

Formally, given the set $\{ c_1, \ldots, c_N \}$ of $N$ counter values embedded by the payload program, the \emph{atomicity delta} is defined as 
\begin{displaymath}
(\max_{i} c_i) - (\min_{j} c_j).
\end{displaymath}
Regarding integrity, \citet{DBLP:journals/di/GruhnF16} did not measure actual memory changes between the start of the capture and the actual acquisition. Instead, they utilized the same counter structure to measure the duration between the starting point $t$ and the mean over all counter values found in a snapshot, i.e. the mean capture time of the payload. This \emph{integrity delta} corresponds to the time frame in which integrity might suffer through intermittent changes.

\begin{figure}[h]
    \centering
    \includegraphics[width=0.5\linewidth]{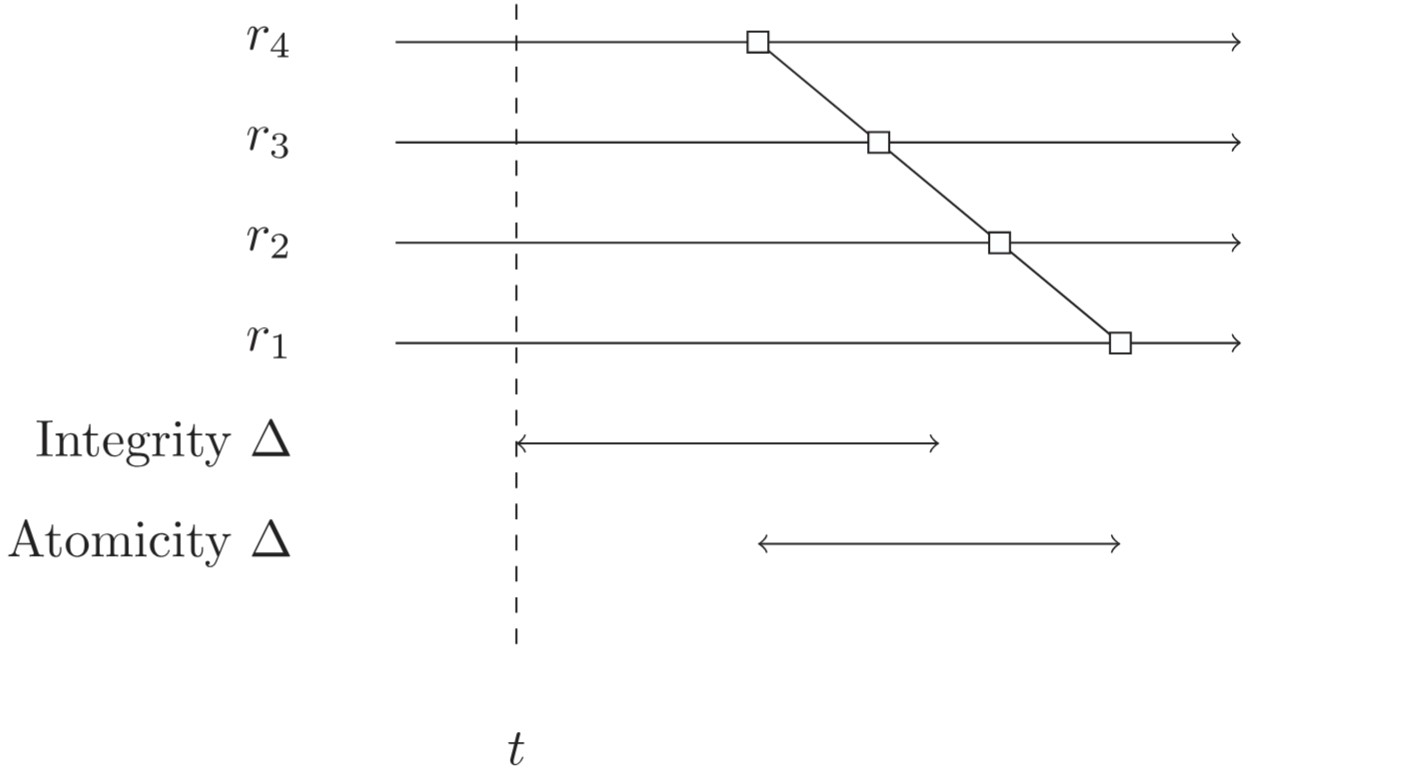}
    \caption{Illustration of atomicity and integrity delta (taken from \citet{DBLP:journals/di/GruhnF16}). Time flows from left to right and is represented by the logical time value embedded in memory regions $r_1$--$r_4$. The atomicity delta corresponds to the maximum distance between counter values in memory while the integrity delta refers to the average distance of counter values to the start time $t$ of the acquisition process.}
    \label{fig:deltas}
\end{figure}

Formally, given the set $\{ c_1, \ldots, c_N \}$ of $N$ counter values and the logical time $t$ at which the decision was made to start the acquisition, the \emph{integrity delta} is defined as 
\begin{displaymath}
\frac{\sum^{N}_{i=1} c_i}{N} - t
\end{displaymath}
Visually, both concepts describe time intervals derived from the payload structure as can be seen in Figure~\ref{fig:deltas}.

% In their work, Gruhn and Freiling compared different categories of main memory acquisition tools on a single, Windows-based setup. While methods like coldboot were able to halt system operations and therefore produced minimal atomicity and integrity deltas, kernel-level tools like WinPmem or DumpIt showed significantly larger delta values. %

% This approach of gauging a snapshot's forensic quality was limited in two ways. First, \citep{DBLP:journals/corr/abs-2505-15921,DBLP:journals/tissec/PaganiFB19} highlighted that the concepts of atomicity and integrity were hard to measure in practice - Gruhn and Freiling only used approximations instead of tracking concrete changes in main memory. Second, page smear was identified as a pressing issue, rendering many snapshots unusable in forensic investigations. This critique was taken up in subsequent work by \citep{DBLP:journals/tissec/OttmannBF24} in 2022, who introduced temporal consistency models (e.g., quasi-instantaneous consistency) to allow for more flexibility. They were further able to devise a way to measure concrete inconsistencies in main memory with the help of vector clocks instead of relying on time-frame approximations. In 2024, \citep{DBLP:journals/dtrap/RzepkaOFB24} applied these measurements again to a Windows-based environment.

\section{Methodology}
\label{sec:methodology}

We now discuss the rationale behind the methodology used in our experiments. 

\subsection{Experimental Design}

The starting point was the question of how the quality of memory acquisition tools evolves over two successive technological hardware/software ``eras'': For replication purposes, we use the technology used by \citet{DBLP:journals/di/GruhnF16} (which was introduced around 2010 and measured 2016) as a baseline and compare it to the following generation of hardware and software (introduced around 2015 and still widely in use today). The three technical domains that have evolved during this time and may have had a significant impact on snapshot quality were (1) advances in hardware, (2) evolving versions of operating systems, and (3) improvements in the acquisition tools themselves. We then formulated the following three main research questions:
\begin{itemize}

    \item[RQ1] Does the transition to modern hardware (e.g., newer DRAM generations, faster CPUs, SSDs) influence tool performance with respect to atomicity and integrity?

    \item[RQ2] What is the effect of evolving operating systems on atomicity and integrity metrics?

    \item[RQ3] How do software-level changes in acquisition tools impact atomicity and integrity?
    
\end{itemize}
To ensure comparability between our findings, we adopted the atomicity and integrity delta definitions of the original publication \citep{DBLP:journals/di/GruhnF16} and also followed the experimental protocol and procedures described therein. We also used the same payload scripts\footnote{Original scripts are still available at \url{https://faui1-files.cs.fau.de/public/rammangler/}} and extraction methods and were able to physically replicate the original setup used in 2016.

To single out specific effects of our three independent variables \emph{hardware}, \emph{OS} and \emph{tools}, we took that original setup and modified only one of these variables at a time. This procedure ensured that any change in the dependent variables (\emph{atomicity delta} and \emph{integrity delta}) could be attributed to a single cause, i.e., a change in one of the independent variables.

\subsection{Pre-Study}

To test and verify our procedures, we conducted a pre-study, trying to replicate selected results from 2016 on the original hardware. While doing so, we noted that the atomicity and integrity deltas observed by \citet{DBLP:journals/di/GruhnF16} could be decreased by upgrading to a USB 3.0 HDD instead of using USB 2.0. Since all tools now produced lower delta results, we concluded that previous findings were artificially inflated and storage I/O acted as a bottleneck. Upgrading to even higher-bandwidth media (e.g., NVMe SSDs via PCIe adapters) allowed all tools to fully exploit their maximum capacity and to clarify tool-intrinsic vs.~hardware-imposed limitations. These results are shown in Table~\ref{tab:storage_comparison}. 

\begin{table}
\caption{Maximum sequential write speeds for different target drives and connections with median atomicity and integrity deltas ($n=25$).}
\centering
\begin{tabular}{llcc}
\toprule
\textbf{Target drive} & \textbf{Tool} & {\textbf{Atom. $\Delta$}} & {\textbf{Integrity $\Delta$}} \\
\midrule
                      & FTK Imager & 2702 & 2261 \\
HDD USB 3.0 (25 MB/s) & DumpIt     & 2701 & 2232 \\
                      & WinPmem    & 2924 & 2422 \\
\midrule
                      & FTK Imager & 1156 & 1115 \\
SSD SATA II (92 MB/s) & DumpIt     & 1426 & 1293 \\
                      & WinPmem    & 1094 & 1099 \\
\midrule
                        & FTK Imager & 612 & 681 \\
SSD SATA III (254 MB/s) & DumpIt     & 767 & 851 \\
                        & WinPmem    & 543 & 684 \\
\midrule
                    & FTK Imager & 559 & 689 \\
SSD M.2 (1576 MB/s) & DumpIt     & 345 & 424 \\
                    & WinPmem    & 447 & 617 \\
\end{tabular}
\label{tab:storage_comparison}
\end{table}

As an example, WinPmem achieved an atomicity delta of 2924 when using an external drive over USB 3.0. When upgrading to an internal SSD over an M.2 interface, WinPmem was able to fully utilize its potential and produced a median atomicity delta of only 447, a reduction by a factor of more than 6. We therefore decided to use an SSD over M.2 as the target disk for all our acquisition experiments to alleviate any artificial bottlenecks due to missing bandwidth. Our measurements therefore correspond to a lower bound, since in practice, acquisition media are often attached through USB which might provide less than ideal bandwidth.

While we used 2 GB of RAM during the pre-study and to investigate RQ3, we upgraded the original 2 GB to 4 GB to be able to run more modern Windows operating systems on the older hardware configuration and to better reflect modern setups encountered by forensic investigators. This, finally, made any direct comparison between the original data of \citet{DBLP:journals/di/GruhnF16} and our results futile, since the wider spread of data through more main memory most probably distorts the results. In contrast to previous plans, we refrained from using the original data as comparison and instead performed every measurement using our improved experimental setup.

\subsection{Hardware and OS Variants}

Based on insights from the pre-study, we used two different hardware configurations: an ``old'' configuration resembling the original setup of \citet{DBLP:journals/di/GruhnF16} as closely as possible (including the use of DDR3 RAM, see Table~\ref{tab:system_config_ddr3}) and a ``next generation'' configuration with hardware that is still widely used today (including the use of DDR4 RAM, see Table~\ref{tab:system_config_ddr4}). For simplicity we refer to the one configuration as DDR3 and the other as DDR4. 
The versions of the different OS variants (Windows 7 and 10) are also given in Tables~\ref{tab:system_config_ddr3} and \ref{tab:system_config_ddr4}. All OS versions were 64-bit (for Intel x86-64), \emph{Virtualization-based Security} (VBS), which we discuss in more detail below, was used in the default mode, i.e., switched off for Windows 10. 

\begin{table}
\caption{System configuration details: DDR3 hardware}
\centering
\begin{tabular}{ll} 
\toprule
\textbf{Component} & \textbf{Value} \\
\midrule
CPU & Intel Core i5-2400 @ 3.10 GHz\\
    & 2 physical cores, 4 threads \\
SDRAM & 4 GB, 1 DIMM @ 1333 MHz \\
Chipset & Intel Q67 \\
OS Drive & WD320AAKX (SATA II) \\
Target drive & Samsung SSD 990 EVO Plus 1TB \\
PCIe used for NVMe & PCIe 2.0 x16 \\
Operating System & Windows 7 Enterprise: 6.1.7601\\
                 & Windows 10 Pro: 10.0.19045.3803 \\
Hardware Base & Fujitsu ESPRIMO P900 E90+ \\
\bottomrule
\end{tabular}
\label{tab:system_config_ddr3}
\end{table}

\begin{table}
\caption{System configuration details: DDR4 hardware}
\centering
\begin{tabular}{ll} 
\toprule
\textbf{Component} & \textbf{Value} \\
\midrule
CPU & Intel Core i3-6100 @ 3.70 GHz\\
    & 2 physical cores, 4 threads \\
SDRAM & 4 GB, 1 DIMM @ 2133 MHz \\
Chipset & Intel H110 \\
OS Drive & WD320AAKX (SATA III) \\
Target drive & Samsung SSD 990 EVO Plus 1TB \\
PCIe used for NVMe & PCIe 3.0 x16 \\
Operating System & Windows 10 Pro: 10.0.19045.3803\\
%                 & Windows 11: 10.0.22621.1702 \\
Hardware Base & Fujitsu ESPRIMO P556 \\
\bottomrule
\end{tabular}
\label{tab:system_config_ddr4}
\end{table}

In comparison to the original setup of 2016, additional small adjustments had to be made for compatibility reasons, e.g., installing Visual C++ redistributables or disabling driver signature enforcement to prevent malfunctions. We deemed those alterations irrelevant in terms of our experimental results as they should not have any measurable impact on the metrics of atomicity and integrity deltas. As described in the original paper, we also disabled the page file to keep all relevant payload structures in main memory.

\subsection{Acquisition Tool Variants}

We included all tools from the kernel-level family used in 2016 and added more recently developed tools from the same category to better capture the current situation. Despite some difficulties when looking for legacy tool versions, we were able to match most of them to the exact version used by \citet{DBLP:journals/di/GruhnF16} or at least as close as possible, as is the case with DumpIt, for which we were only able to acquire a version from around the same time instead of the exact same version. The resulting set of acquisition tools together with their metadata is shown in Table~\ref{tab:tool_versions}.

\begin{table}
\caption{Tools and versions utilized in the ``Old'' ($\approx$2016) and ``New'' configurations. Magnet RAM Capture and Belkasoft RAM Capturer were not used in the original study.}
\centering
\begin{tabular}{l c c c c}
\toprule
              & \multicolumn{2}{c}{Setup ``Old''}    & \multicolumn{2}{c}{Setup ``New''} \\
\textbf{Tool} & \textbf{Version} & \textbf{Released} & \textbf{Version} & \textbf{Released} \\
\midrule
FTK Imager    & 3.1.1            & 16.10.2010        & 4.7.1            & January 2022 \\
DumpIt        & 1.3.2.20110401   & 01.04.2011        & 3.6              & 17.01.2023 \\
WinPmem       & 1.6.2            & 13.10.2020        & 2.0.1            & 23.10.2024 \\
Magnet RAM Capture &            &                   & 1.2              & 24.07.2019  \\
Belkasoft RAM Capturer &         &                   & unclear          & unclear  \\
\bottomrule
\end{tabular}
\label{tab:tool_versions}
\end{table}

\begin{comment}
\begin{table}[h!]
\centering
\begin{tabular}{l c c}
\toprule
\textbf{Tool} & \textbf{Version} & \textbf{Released}  \\
\midrule
FTK Imager & 4.7.1 & January 2022 \\
DumpIt & 3.6 & 17.01.2023 \\
WinPmem & 2.0.1 & 13.10.2020  \\
Magnet RAM Capture & 1.2 & 24.07.2019  \\
Belkasoft RAM Capturer & unclear & unclear  \\
\bottomrule
\end{tabular}
\caption{Tool versions utilized in our experiments.}
\label{tab:tool_versions}
\end{table}
\end{comment}

\subsection{Use of Statistics}

In contrast to statistical methods employed by \citet{DBLP:journals/di/GruhnF16}, we did not use worst-case-figure reporting but instead opted for full-sample statistics, i.e., mean, median, standard deviation, and unbiased standard deviation (USD). The empirical relative standard deviation (RSD) was not used as a convergence criterion for the sample size (targeting RSD \> 10\%). Instead, a fixed sample size of $n=25$ was chosen.  Statistical testing (parametric paired $t$-tests or non-parametric Wilcoxon tests, depending on normality as assessed by the Shapiro–Wilk test) was employed to determine the significance of observed differences, using ``ns'' (non-significant) notation by the usual $p$-value thresholds of $p>0.05$ (ns), $p<0.05$ (``*'', significant), $p<0.005$ (``**'', strongly significant) and $p<0.0005$ (``***'', highly significant).

\subsection{Overall Design}

\begin{table}
\caption{All experiments performed, always comparing the results from hardware/software setup on the left (setup A) with the hardware/software setup on the right (setup B) in which exactly one of the independent variables (hardware, OS, tools) was changed. Note that RQ3 was studied using 2 GB of RAM to be able to use ``old'' tools.}
\centering
\begin{tabular}{l c c c c c c}
\toprule
& \multicolumn{3}{c}{\textbf{Setup A}} & \multicolumn{3}{c}{\textbf{Setup B}} \\
\cmidrule(lr){2-4} \cmidrule(lr){5-7}
\textbf{RQ} & \textbf{HW} & \textbf{OS} & \textbf{Tool} & \textbf{HW} & \textbf{OS} & \textbf{Tool} \\
\midrule
RQ1 & DDR3 & Win10 & New & DDR4 & Win10 & New \\
RQ2 & DDR3 & Win7  & New & DDR3 & Win10 & New \\
RQ3 & DDR3 (2GB) & Win7 & Old & DDR3 (2GB) & Win7 & New \\
\bottomrule
\end{tabular}
\label{tab:experiments}
\end{table}

Table~\ref{tab:experiments} shows the set of experiments performed and the research questions we addressed with each combination. 
To isolate the effect of each independent variable, experiments were arranged in such a way that only one dimension (tool version, hardware, or OS) was changed at a time, keeping all others constant. Selected Windows OS versions included those commonly in use during the respective hardware era (e.g., Windows 7 and 10), subject to driver and compatibility constraints.

For each experiment, we then used the specified variants of the independent variables (hardware, software and OS) and then acquired 25 main memory snapshots with each of the tools using the same experimental protocol as \citet{DBLP:journals/di/GruhnF16}. This resulted in a total of 975 experiments which were conducted. The gathered snapshots were then analyzed to extract values of the dependent variables (atomicity and integrity delta). These outcomes were then subjected to statistical analysis to infer any significant differences in terms of these variables.

\section{Effects of Hardware}
\label{sec:hardware}

This section evaluates how advances in hardware, particularly the transition from DDR3 to DDR4, impact the atomicity and integrity deltas of main memory snapshots.

\begin{table}%[H]
\caption{Atomicity and Integrity deltas of different tools on DDR3 and DDR4 hardware.}
\centering
\begin{tabular}{llcccc}
\toprule
\textbf{Setup} & \textbf{Tool} & \multicolumn{2}{c}{\textbf{Atomicity $\Delta$}} & \multicolumn{2}{c}{\textbf{Integrity $\Delta$}} \\
\cmidrule{3-4} \cmidrule{5-6}
&  & \textbf{Median} & \textbf{USD} & \textbf{Median} & \textbf{USD} \\
\midrule
\multirow{5}{*}{DDR3} 
& Belkasoft & 1661 & 140 & 976 & 64 \\
& DumpIt & 6980 & 138 & 4248 & 191 \\
& FTK Imager & 3550 & 86 & 1898 & 180 \\
& Magnet & 3918 & 94 & 1761 & 289 \\
& WinPmem & 818 & 18 & 645 & 79 \\
\midrule
\multirow{5}{*}{DDR4} 
& Belkasoft  & 1736 & 154 & 807 & 40 \\
& DumpIt & 4595 & 40 & 2091 & 77 \\
& FTK Imager & 2278 & 144 & 1224 & 142 \\
& Magnet & 2283 & 486 & 1256 & 256 \\
& WinPmem & 884 & 24 & 612 & 45 \\
\bottomrule
\end{tabular}
\label{tab:results:hardware}
\end{table}

\begin{table}%[H]
\caption{Changes in median and their significance for Atomicity and Integrity across tools.}
\centering
\begin{tabular}{lcccc}
\toprule
\textbf{Tool} & \multicolumn{2}{c}{\textbf{Atomicity $\Delta$}} & \multicolumn{2}{c}{\textbf{Integrity $\Delta$}} \\
\cmidrule{2-3} \cmidrule{4-5}
& \textbf{Change} & \textbf{Signif.} & \textbf{Change} & \textbf{Signif.} \\
\midrule
Belkasoft & 4.52\% & ns & -17\% & *** \\
DumpIt & -34.17\% & *** & -51\% & *** \\
FTK Imager & -35.83\% & *** & -36\% & *** \\
Magnet & -41.73\% & *** & -29\% & *** \\
WinPmem & 8.07\% & *** & -5\% & ns \\
\bottomrule
\end{tabular}
\label{tab:change_median:hardware}
\end{table}

The results are shown in Tables~\ref{tab:results:hardware} and \ref{tab:change_median:hardware}. Upgrading from DDR3 to DDR4 produced mixed results in terms of atomicity and integrity deltas. Some tools clearly profited from more recent hardware iterations, as was the case with DumpIt, FTK Imager and Magnet RAM Capture, which all produced snapshots with an atomicity delta reduced by around a third in a statistically significant way. In contrast, the product by Belkasoft and WinPmem did not seem to benefit at all from DDR4 and its improvements, yielding either non-significant differences in snapshot quality or even a slight increase in atomicity delta. 

We also observed an overall decrease in the variance of atomicity deltas when upgrading to DDR4.%

Between DDR3 and DDR4, median integrity deltas decreased between 29–51\% across tools. Again, within this interval, Belkasoft RAM Capturer and WinPmem were not able to fully leverage the benefits of more recent hardware in contrast to the other tools included in this experiment. 

Again, we observed a slight decrease in variance on the DDR4 platform with regard to the integrity deltas.

\begin{figure}%[H]
  \includegraphics[width=0.75\linewidth]{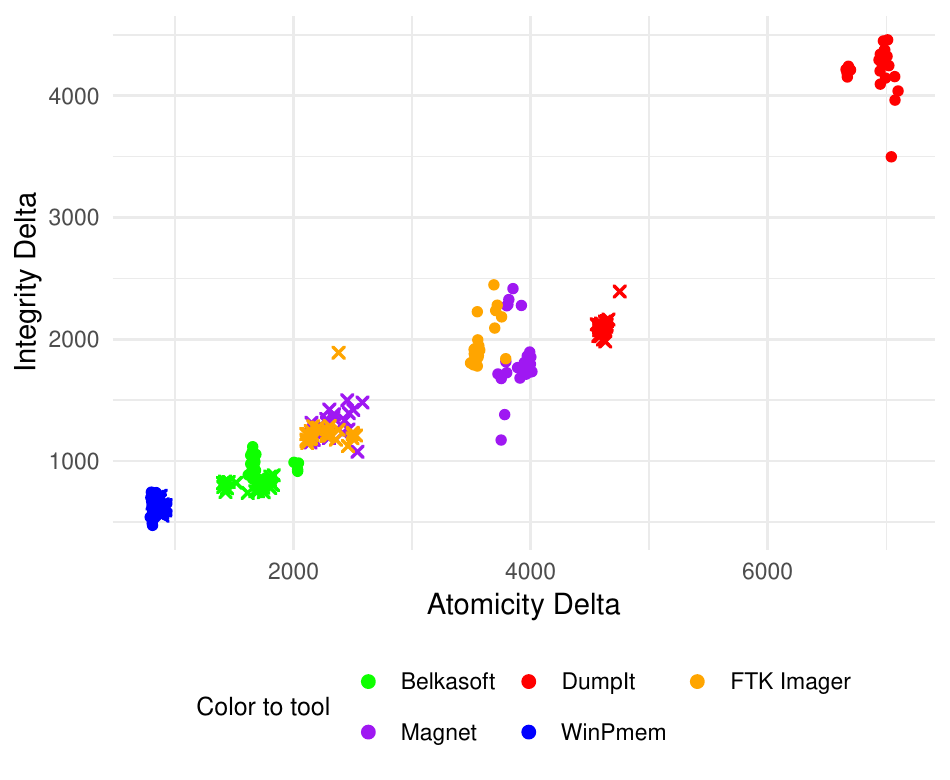}
    \caption{Scatterplot comparing outcomes from DDR3 (dot) versus DDR4 (x) hardware platforms.} 
    \label{fig:scatterplot:hardware} 
\end{figure}

Figure \ref{fig:scatterplot:hardware} shows how WinPmem already performed well on DDR3, leaving it less room for improvement in contrast to other tools like DumpIt, which started out from a higher delta level and thus had greater potential for more favorable results.

\section{Effects of the Operating System}
\label{sec:os}

We now assess how the release of a new Windows operating system has influenced the quality of resulting main memory snapshots in terms of atomicity and integrity delta.

%We now assess how recent iterations of the Windows operating system have influenced the quality of resulting main memory snapshots in terms of atomicity and integrity delta.

\subsection{Moving from Windows 7 to Windows 10}

We evaluated differences in atomicity and integrity deltas on Windows 7 compared to Windows 10. The results are shown in Tables~\ref{tab:results:os} and \ref{tab:change_median:os}. In general, upgrading the OS lead to increased outcomes regarding both atomicity and integrity deltas. This trend was visible and almost always statistically significant across all tools employed in this experiment.

\begin{table}%[H]
\caption{Atomicity and Integrity deltas of different tools on Windows 7 (W7) and Windows 10 (W10).}
\centering
\begin{tabular}{llcccc}
\toprule
\textbf{Setup} & \textbf{Tool} & \multicolumn{2}{c}{\textbf{Atomicity $\Delta$}} & \multicolumn{2}{c}{\textbf{Integrity $\Delta$}} \\
\cmidrule{3-4} \cmidrule{5-6}
&  & \textbf{Median} & \textbf{USD} & \textbf{Median} & \textbf{USD} \\
\midrule
\multirow{5}{*}{W7} 
& Belkasoft & 553 & 259 & 640 & 89 \\
& DumpIt & 4418 & 1211 & 3417 & 121 \\
& FTK Imager & 962 & 462 & 1066 & 108 \\
& Magnet & 1671 & 651 & 1143 & 61 \\
& WinPmem & 449 & 226 & 608 & 94 \\
\midrule
\multirow{5}{*}{W10} 
& Belkasoft  & 1661 & 140 & 976 & 64 \\
& DumpIt & 6980 & 138 & 4248 & 191 \\
& FTK Imager & 3550 & 86 & 1898 & 180 \\
& Magnet & 3918 & 94 & 1761 & 289 \\
& WinPmem & 818 & 18 & 645 & 79 \\
\bottomrule
\end{tabular}
\label{tab:results:os}
\end{table}

\begin{table}%[H]
\caption{Changes in median and their significance for Atomicity and Integrity across tools.}
\centering
\begin{tabular}{lcccc}
\toprule
\textbf{Tool} & \multicolumn{2}{c}{\textbf{Atomicity $\Delta$}} & \multicolumn{2}{c}{\textbf{Integrity $\Delta$}} \\
\cmidrule{2-3} \cmidrule{4-5}
& \textbf{Change} & \textbf{Signif.} & \textbf{Change} & \textbf{Signif.} \\
\midrule
Belkasoft & 200.36\% & *** & 53\% & *** \\
DumpIt & 57.99\% & *** & 24\% & *** \\
FTK Imager & 269.02\% & *** & 78\% & *** \\
Magnet & 134.47\% & *** & 54\% & *** \\
WinPmem & 82.18\% & *** & 6\% & ns \\
\bottomrule
\end{tabular}
\label{tab:change_median:os}
\end{table}

Some acquisition tools seemed to be more sensitive to the change in operating system than others. As an example, the median atomicity delta produced by WinPmem increased by 82 \% between the two OS versions, while the use of FTK Imager on Windows 10 lead to an increase of around 269 \% in atomicity deltas compared to its performance on Windows 7. 

The same overall pattern could be observed in terms of integrity deltas: While all tools produced higher median integrity deltas on Windows 10 compared to its predecessor, the magnitude of this increase ranged from 6 \% (WinPmem, not significant) to 78 \% (FTK Imager, highly significant).

While looking at variance in the data, we noticed a marked decrease in the spread of atomicity deltas on Windows 10. So while all tools produced worse results on the newer OS, they did so in a more predictable way, reducing the statistical interval of likely outcomes. No similar pattern was visible when examining the integrity delta outcomes between Windows 7 and Windows 10, with some tools producing more compact integrity delta spreads while other tools exhibited slightly increased variance.

\begin{figure}%[H] 
    \includegraphics[width=0.75\linewidth]{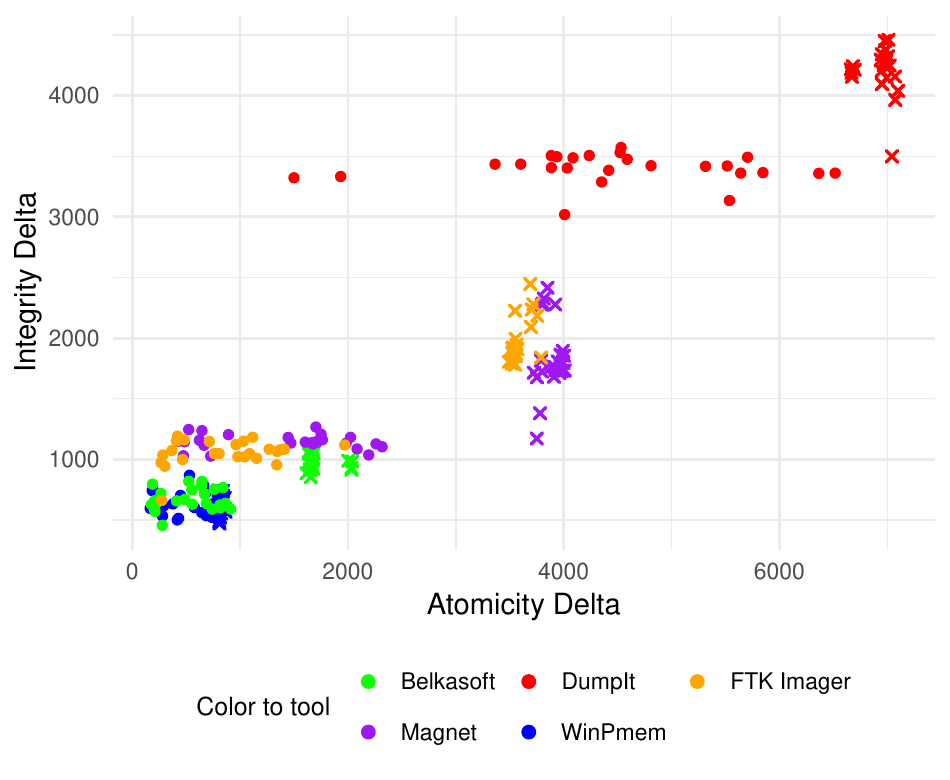}
    \caption{Scatterplot comparing outcomes on Windows 7 (dot) versus Windows 10 (x).} 
    \label{fig:os7to10} 
\end{figure}

Visually, we can trace the reduction in atomicity delta variance as more compact data clusters on the horizontal axis in Fig.~\ref{fig:os7to10}. We can also note how some tools, e.g. FTK Imager and the Magnet RAM Capture, seem to react to the change in Windows version in a strikingly similar manner, not only in median but also in distributional properties.

%Discuss scatterplot in Fig.~\ref{fig:os7to10}.%

\section{Effects of Memory Acquisition Tools}
\label{sec:tools}

This section evaluates how developments made to the acquisition tools themselves have impacted the forensic quality of the resulting snapshots over time. For this purpose, we compared snapshots resulting from the tool versions used in the experiments by \citet{DBLP:journals/di/GruhnF16} with their newest version available in 2024. The results are shown in Tables~\ref{tab:results:tools} and \ref{tab:change_median:tools}.

\begin{table}%[H]
\caption{Atomicity and Integrity deltas of different tools from 2016 and 2024}
\centering
\begin{tabular}{llcccc}
\toprule
%\textbf{Version} 
& \textbf{Tool} & \multicolumn{2}{c}{\textbf{Atomicity $\Delta$}} & \multicolumn{2}{c}{\textbf{Integrity $\Delta$}} \\
\cmidrule{3-4} \cmidrule{5-6}
&  & \textbf{Median} & \textbf{USD} & \textbf{Median} & \textbf{USD} \\
\midrule
\multirow{3}{*}{2016} 
& DumpIt & 345 & 32 & 424 & 192 \\
& FTK Imager & 559 & 89 & 689 & 52 \\
& WinPmem & 447 & 56 & 617 & 55 \\
\midrule
\multirow{5}{*}{2024} 
& DumpIt & 2585 & 262 & 2264 & 52\\
& FTK Imager & 553 & 67 & 725 & 76 \\
& WinPmem & 329 & 11 & 534 & 56 \\
& Belkasoft  & 375 & 82 & 431 & 51 \\
& Magnet & 903 & 88 & 847 & 86 \\
\bottomrule
\end{tabular}
\label{tab:results:tools}
\end{table}

\begin{table}%[H]
\caption{Changes in median and significance for Atomicity and Integrity across tools.}
\centering
\begin{tabular}{lcc|cc}
\toprule
\textbf{Tool} & \multicolumn{2}{c|}{\textbf{Atomicity $\Delta$}} & \multicolumn{2}{c}{\textbf{Integrity $\Delta$}} \\
\cmidrule{2-3} \cmidrule{4-5}
& \textbf{Change} & \textbf{Signif.} & \textbf{Change} & \textbf{Signif.} \\
\midrule
DumpIt & 649.28\% & *** & 434\% & *** \\
FTK Imager & -1.07\% & ns & 5\% & * \\
WinPmem & -26.40\% & *** & -13\% & *** \\
\bottomrule
\end{tabular}
\label{tab:change_median:tools}
\end{table}

When comparing snapshot quality in terms of atomicity, only WinPmem was able to achieve better results solely based on the tool's own further development. FTK Imager was not able to achieve markedly better results as a slight decrease in atomicity could be observed that proved to be statistically insignificant. WinPmem and FTK Imager were able to reduce the unbiased standard deviation of atomicity deltas.

Two additional tools were included in our evaluation that were not available or included in the original 2016 study, namely Belkasoft RAM Capturer and the RAM Capturer by Magnet Forensics. Both tools in their most recent version achieved mixed results in terms of atomicity compared to the other acquisition tools already used in 2016. While the product by Belkasoft came in second place after WinPmem, the RAM Capturer by Magnet achieved second to last results in terms of atomicity.

The one tool that contrasted all of those trends in the data was DumpIt, which significantly increased its atomicity delta outcomes in the 2024 version compared to its predecessor from 2016 by a factor of seven while also producing much more unpredictable results, i.e. wider spreads of atomicity deltas.

\begin{figure}%[H]
    \includegraphics[width=0.75\linewidth]{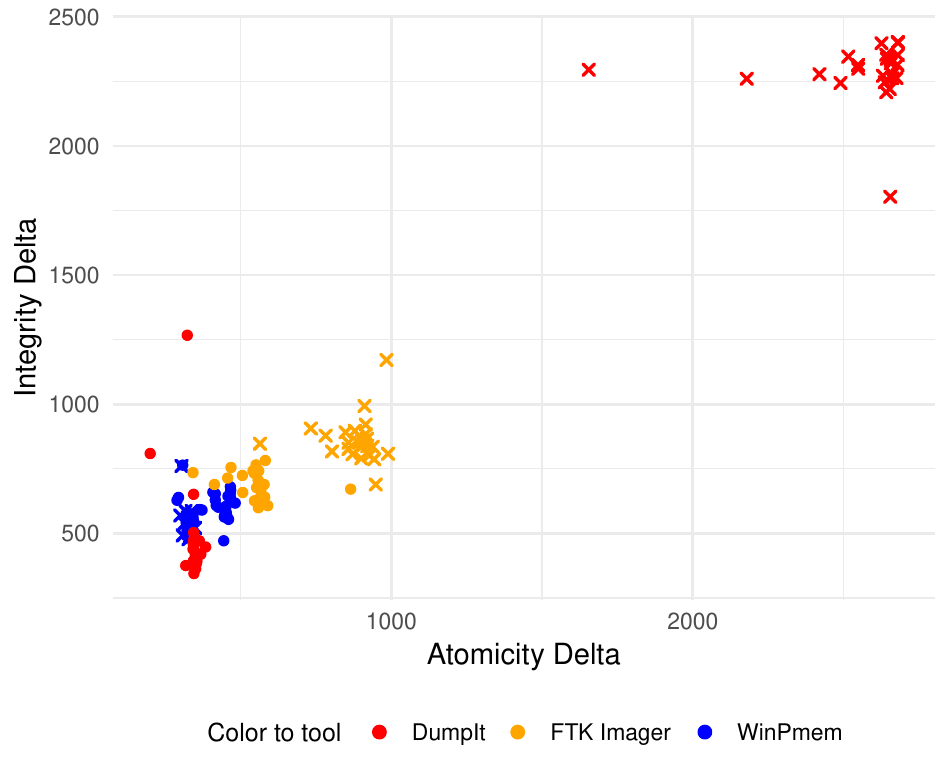} 
    \caption{Scatterplot comparing outcomes from older (dot) versus newer (x) acquisition tool versions.} 
    \label{fig:scatterplot:tools} 
\end{figure}

Regarding the integrity of snapshots, a similar trend could be observed. While WinPmem was able to create snapshots with slightly lower integrity deltas, the FTK Imager from 2024 showed almost stable results compared to those taken with the 2016 version. DumpIt negatively stood out both in terms of atomicity and integrity.

Fig.~\ref{fig:scatterplot:tools} visually illustrates a shift in the performance ranking of acquisition tools over the last decade: DumpIt moved to higher atomicity and integrity delta levels, while its 2016 equivalent was surpassed by the modern version of WinPmem.

Overall, it appears that some tools seem to have become their own bottleneck due to inefficiencies introduced to their code between 2016 and 2024. To pinpoint this in the case of DumpIt, we performed supplemental measurements to try and explain some unusual behavior. First, we noticed that the 2016 version wrote chunks of 2048 bytes to disk, resulting in 4109 write operations while the 2024 version used 4096 byte chunks and needed 961 write operations. At first, this should result in a performance improvement, because less transfers with increased size should lead to more data being transferred to disk. But this is only true if the time between the start of two transfers stays constant, and this did not hold with DumpIt. Using DiskMonitor, we measured a significant increase in time between two transfers to disk in the 2024 version compared to the 2016 version. This trend might directly offset the positive development regarding chunk size, but without more knowledge about the original source code this finding is rather speculative.

\section{Discussion}
\label{sec:pasttenyears}

In contrast to our initial expectations to find a general (positive) trend of improvement across all domains due to increased physical capabilities, refined memory acquisition methods and several years of Windows kernel development, our data showed mixed and even partly contradictory results.

\subsection{Memory Hardware Bandwidth needs to be Supported}

SDRAM design improvements like bank grouping, increased access frequencies and more bandwidth between controllers, chipsets and actual SDRAM all point in the same direction: faster memory I/O, which should in turn decrease the duration of its acquisition. Since atomicity and integrity deltas are dependent on that time frame, more recent hardware should result in lower, i.e. improved delta values. 

While our data confirmed this hypothesis in general, not every acquisition tool was able to leverage more modern hardware. Some tools did not profit from increased I/O bandwidth to main memory, as can be seen by example of DumpIt 3.6. In all our setups, DumpIt 3.6 only used around 120 MB/s of disk I/O to write its dumps to the target drive, most likely due to inefficiencies introduced to its source code. So while being self-impaired in this way, it still was able to profit from newer hardware. Therefore, one hypothesis could be that bandwidth alone is not the deciding factor when it comes to the forensic quality of snapshots, other mechanisms like the interplay between the injected kernel-level driver and actual SDRAM appear to be relevant as well. Alas, since most acquisition tools remain closed-source, we could not find further evidence to support or disprove that statement.

% Future research into how these tools might do so by interacting more efficiently with modern hardware is advised - although this will be challenging as the acquisition tool landscape consists of mostly closed-source products.

\subsection{OS Bloat Restrains Software Acquisition}

Our data unexpectedly showed that a newer operating system led to snapshots with increased median atomicity and integrity delta values. Interestingly, \emph{all} tools were negatively influenced by the change in this independent variable, which allows us to conclude that the influencing factors with regard to changes in operating systems must work on a very low level to be able to influence all tools in the same way. % while not being VBS, since that was disabled on our Windows 10 setup.

% Regarding recent Windows operating systems, we saw an opposing trend: the newer the OS, the worse the resulting snapshot quality. The prevalent closed-source nature forced us to use indirect timing information to at least narrow down the problem domain. Future research may be able to pinpoint more clearly how forensic tools might better cope with these limiting influences.

\subsection{Tools May Become Their Own Bottleneck}

In sum, there was no clear or uniform trend visible as to how development efforts have impacted the forensic tool landscape over time: Some tools did improve their performance, some did not. The most positive example was WinPmem \citep{DBLP:journals/di/StuttgenC14}: Not only did it generate even more favorable results in its 2024 version compared to 2016 version, its repository and changelogs are also relatively detailed and kept up to date. For this reason, it was easy to ascertain the main reasons for the significant improvement in performance. Among others, the maintainers updated the mechanism responsible for transferring chunks of data between main memory, the kernel-level implant and the user-level tool by employing the new Fast I/O driver method. Based on these and other changes or refactoring, it was able to perform significantly better.

All other acquisition software was closed-source and we therefore could not make similarly transparent statements about the reasons for the over- or underperformance their more recent and older versions. Especially in the case of DumpIt, it would have been quite insightful to know what changes were made to the codebase and how they caused the significantly worse forensic performance we were able to observe.

\subsection{Did Things Get Better?}

\begin{figure}
    \includegraphics[width=0.75\linewidth]{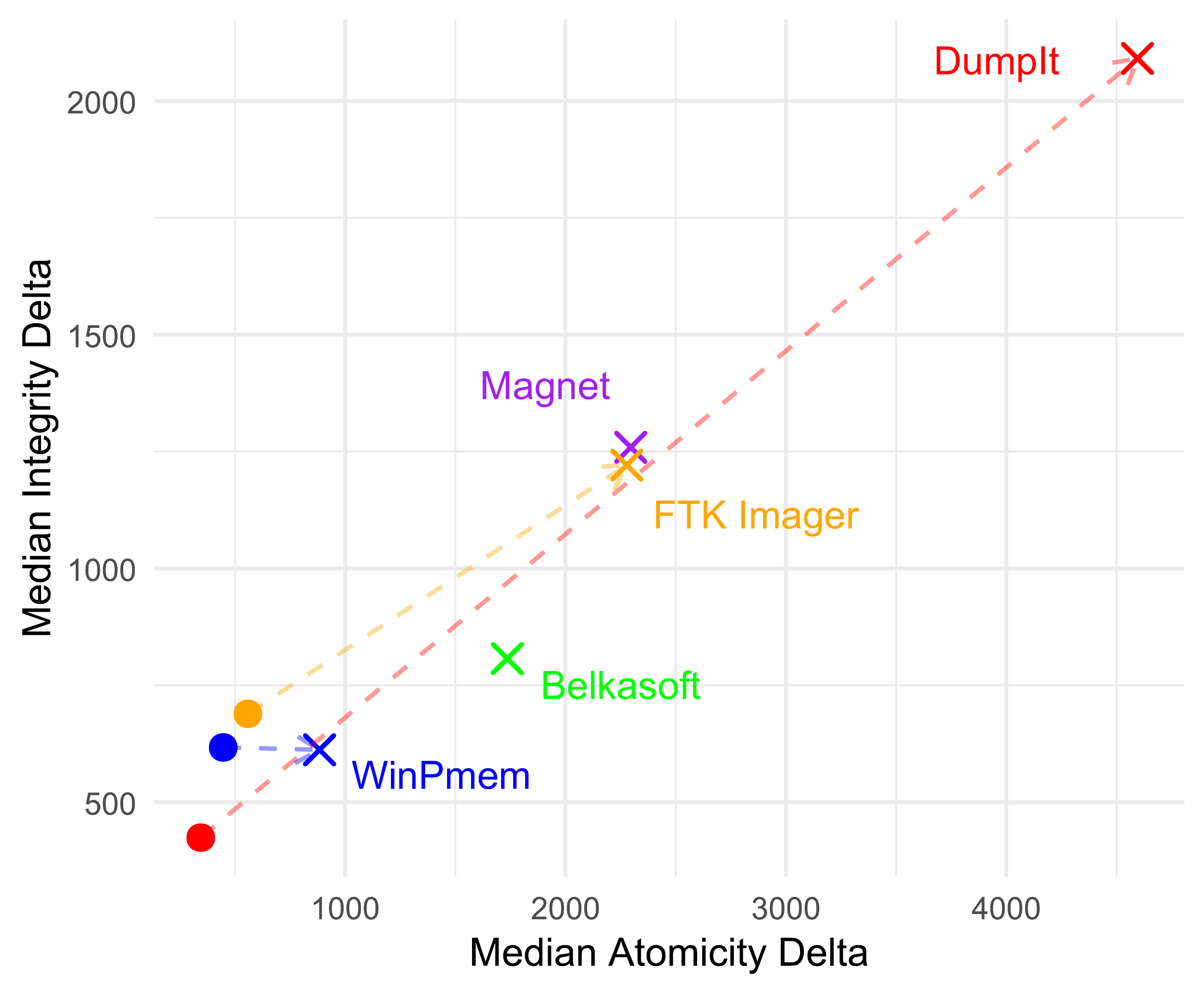}  
    \caption{Comparison between median atomicity and integrity data from a ten year old setup (dot) and a more recent one (x).} 
    \label{fig:overall:tools} 
\end{figure}

To see how all these findings come together, we compare the combination of all results from the two hardware/software eras that are about five years apart. The rounded dots in Figure~\ref{fig:overall:tools} represent medians for each tool evaluated by us on the old setup from 2016, only modified by adding an NVMe SSD as the target disk. The x-points mark the corresponding median results from the modern version of the same tool on DDR4 hardware running Windows 10, again with the NVMe SSD and now 4GB as opposed to 2GB of SDRAM.

The direction of change is obvious: Every acquisition method now performs worse in terms of atomicity and integrity. However, the magnitude of that change greatly depends on the tool. Targeted improvements over time made WinPmem almost immune to the overall demise. Based on its changelogs, FTK Imager did not receive the same level of attention and was consequently impacted by the overall decline. Suspected modifications to DumpIt's codebase amplified adverse outcomes in that regard. Newer tools did not perform any better than some maintained for over a decade. 

\subsection{The Case of Windows 11}

In addition to our main results we tested our selection of acquisition tools on the DDR4-based setup, but now employing Windows 11 as the most recent iteration of Microsoft’s operating system.
The data we collected showed that Windows 11 led to snapshots with increased median atomicity and integrity delta values compared to Windows 10 across all tools employed, as can be seen in absolute values in Fig.~\ref{tab:results:os2} and in relative terms in Fig.~\ref{tab:change_median:os2}, categorizing these changes as statistically significant.

\begin{table}%[H]
\caption{Atomicity and Integrity deltas of different tools on Windows 10 (W10) and Windows 11 (W11).}
\centering
\begin{tabular}{llcccc}
\toprule
\textbf{Setup} & \textbf{Tool} & \multicolumn{2}{c}{\textbf{Atomicity $\Delta$}} & \multicolumn{2}{c}{\textbf{Integrity $\Delta$}} \\
\cmidrule{3-4} \cmidrule{5-6}
&  & \textbf{Median} & \textbf{USD} & \textbf{Median} & \textbf{USD} \\
\midrule
\multirow{5}{*}{W10} 
& Belkasoft & 1736 & 154 & 807 & 40 \\
& DumpIt & 4595 & 40 & 2091 & 77 \\
& FTK Imager & 2278 & 144 & 1221 & 142 \\
& Magnet & 2283 & 486 & 1256 & 256 \\
& WinPmem & 884 & 24 & 612 & 45 \\
\midrule
\multirow{5}{*}{W11} 
& Belkasoft  & 1891 & 74 & 718 & 41 \\
& DumpIt & 4616 & 151 & 2211 & 138 \\
& FTK Imager & 2886 & 56 & 1196 & 241 \\
& Magnet & 2809 & 88 & 1272 & 76 \\
& WinPmem & 1692 & 62 & 885 & 54 \\
\bottomrule
\end{tabular}
\label{tab:results:os2}
\end{table}

\begin{table}%[H]
\caption{Changes in median and significance for Atomicity and Integrity across tools.}
\centering
\begin{tabular}{lcccc}
\toprule
\textbf{Tool} & \multicolumn{2}{c}{\textbf{Atomicity $\Delta$}} & \multicolumn{2}{c}{\textbf{Integrity $\Delta$}} \\
\cmidrule{2-3} \cmidrule{4-5}
& \textbf{Change} & \textbf{Signif.} & \textbf{Change} & \textbf{Signif.} \\
\midrule
Belkasoft & 8.93\% & *** & -11\% & *** \\
DumpIt & 0.46\% & ns & 6\% & *** \\
FTK Imager & 26.69\% & *** & -2\% & ns \\
Magnet & 23.04\% & *** & 1\% & ns \\
WinPmem & 91.40\% & *** & 45\% & *** \\
\bottomrule
\end{tabular}
\label{tab:change_median:os2}
\end{table}

One explanation for this observation might be virtualization-based security (VBS), which creates a secure execution environment within Windows for sensitive computations like code integrity checks. It uses Hyper-V to completely virtualize the operating system and to partition it into two guest systems, one for regular or common tasks and one for securely isolating critical processes. The underlying hypervisor ensures security through separation of resources. VBS is enabled on newer Windows installations by default if the underlying hardware platform supports it. In our lab, it was enabled for Windows 11 and disabled in our Windows 10 setup, representing the default behaviour.

This virtualization presents two challenges: first, snapshot quality clearly suffers in practice. Second, it questions the validity of comparing results from Windows 11 to our previous findings. Windows 7 and 10 operate on bare-metal, and their memory snapshots represent the physical address space of the actual machine. On Windows 11, the acquisition tool is executed within a virtualized guest and captures (only) its (guest) physical address space, leaving out protected memory regions and going through an additional layer of address translation \cite{ERNW}. In essence, acquisition tools now operate in a fundamentally different environment and produce a new kind of (incomplete) snapshot. 
So obviously, virtualization is a confounding factor.

Simply disabling VBS before the acquisition to alleviate these problems is not an option, since it requires a reboot that would destroy valuable evidence found in volatile main memory. It is therefore a task of future research to better understand the implications of VBS on snapshot quality and on its content before any valid quality measurements and comparisons can be made, especially with prior results like those we presented here.

\section{Threats to Validity}

Several aspects of our experimental design may limit the validity our results. While we tried to isolate the effects of hardware and software advancements on quality metrics by changing only one major factor and keeping many others constant, e.g., the 64-bit address length or letting every system rest for one minute to introduce a comparable state, many other parameters may influence the measurement results and introduce bias.

The first limitation is the use of evaluation metrics of atomicity and integrity deltas. While they are admittedly rather coarse, they are also easy to measure. As we initially attempted to replicate the original experiments of \citet{DBLP:journals/di/GruhnF16}, we kept these metrics for our experiments.

Similarly, we used the original experimental setup that allocated 512 MiB of RAM for the payload. Since for most experiments we had upgraded the size of available RAM from 2 GB to 4 GB, we could have increased the allocated memory chunk used for counters as well. Since the measurement values of atomicity and integrity deltas were generally rather high, we believe that an increase in allocation size would only have scaled the individual measurements and not changed their statistical relation. 

While we used hardware from 2015, the tools we used were from today, which might appear unfair. But we needed to choose two configurations for tools, one of which being those used in the original study. We opted for current tool versions instead of artificially limiting the versions of the tools to older ones. Since the DDR4 hardware setup is still rather common in practice, we opted for current tools to maximize the distance in measurement for this parameter.  

We limited our scope to Windows 7 and 10 and only briefly investigated the implications of Windows 11 as more specific research is needed here. In consequence, we did not evaluate more recent DDR5 SDRAM platforms as they are usually paired with Windows 11. Since 8 GBs of RAM and more are typical in  setups today, we still tried to reflect this trend by compromising with 4 GB in our lab, 2 GB above official recommendations for Windows 10 (2 GB for 64-bit installations). 

%It may also be argued that 4 GB of RAM is not representative for a Windows 11 system today (8 GB are recommended). We opted for 4 GB as a middle ground that worked for Windows 7 too, but certainly the behavior of Windows 11 may be negatively affected by this choice.

%We also did not use DDR5 RAM, even though it can be considered state of the art today. Since our starting point was the original study using DDR3, we opted for the ``next'' but still widely used hardware setup with DDR4. We carefully tried to keep other parameters (types of memory sticks, use of single-channel memory, number of physical cores, 64-bit OS) as close together as possible.

%We did also not investigate the effects of Virtualization-based Security (VBS), a hypervisor layer that is off by default in Windows 10 and generally turned on in Windows 11. The performance penalty may be negative on Windows 11, but we chose to use the default configurations because these are those encountered most in practice. 

We also did not attempt to influence or cancel out the OS bloat caused by excessive use of background processes like OneDrive in Windows 10. This is because we wanted to compare hardware and tools in their ``natural surroundings'', i.e., those using default settings which are commonly encountered in practice. 

There may also be a bias with respect to using the new versions of the acquisition tools on the ``old'' Windows 7, since newer tools may rely on newer kernel features only available in Windows 10. However, the same may be true for tools that may rely on kernel features only available in Windows 7 which are used in compatibility mode. 

%In another way, neither two setups are perfectly comparable: Our hardware differs in cores and its ability to multithread, modern iterations of Windows (11) have potentially skewing features like VBS enabled by default and may run more background processes, as in our setup.

%This might induce the desire to level the playingfield as best as possible by disabling VBS on Windows 11, by manually shutting down background processes like OneDrive until a similar load is achieved. However, this approach isn’t really practical, because if strictly followed through, one might end up with a configuration that hardly resembles reality. Sure, it’s a “fair” state from a scientific — but so optimized that it’s artifical. After all, VBS is enabled by default on real installations, and an investigator might very well get into scenarios in which newer tools must be executed on older hardware.

In general, many more parameters can and need to be investigated, such as non-Windows operating systems and even newer hardware generations. But while some of our setups are not perfectly comparable, they do not have to (as long as one is still aware of these differences). General advancements in hard- or software do encompass many different improvements, and we wanted to reflect this general change over time without detaching our work so far from practice that it has limited value to forensic investigators. 

%(-> Future Work: try to more isolate these effects, maybe something interesting comes out. -> nevertheless interesting to find out)

\section{Conclusions}
\label{sec:conclusions}

This work examined how advances in hardware, operating system and tooling have influenced the quality of the snapshots in terms of atomicity and integrity. We built upon earlier work by \citet{DBLP:journals/di/GruhnF16} to increase our understanding of current trends and developments around the memory acquisition process. Unfortunately, technical innovations did not generally have a positive effect on both atomicity and integrity with some exceptions which warrant further inquiries.

In 2016, Windows 7 was used to evaluate a set of memory acquisition tools. We showed that upgrading to Windows 10 did not improve the forensic quality of snapshots in terms of atomicity and integrity. Moving to Windows 11 proved to be even more detrimental and posed open questions about new virtualization mechanics and their effects on snapshot quality. Timing experiments showed that tools simply took longer to execute on the newer operating systems, pointing to inefficiencies that could have been introduced to the Windows kernel.

On a positive note, we observed the potential of good software maintenance: Between 2016 and 2024, all tools evaluated were modified by their developers, but with varying diligence. While tools like WinPmem were carefully adapted to newer Windows environments and showed how sensible development efforts can have a positive impact on atomicity and integrity, some products even worsened over time. Due to the closed-source nature of most of them, we can only speculate over the true reasons for this development. In total, this shows that developers can have a notable impact on their tools, and that the process of forensic memory acquisition is deeply embedded into a set of influencing factors that all evolve over years, sometimes with detrimental impact on forensic soundness. 

%To keep up with all these changes, tool developers must therefore check regularly whether their product still fits the current environment and should introduce carefully tested patches.

\bibliographystyle{ACM-Reference-Format}
\bibliography{references}

@String{Computing = "Computing" }

@String{Computer = "{IEEE} Computer" }

@article{DBLP:journals/di/GruhnF16,
  author       = {Michael Gruhn and
                  Felix C. Freiling},
  title        = {Evaluating atomicity, and integrity of correct memory acquisition
                  methods},
  journal      = {Digit. Investig.},
  volume       = {16 Supplement},
  pages        = {S1--S10},
  year         = {2016},
  url          = {https://doi.org/10.1016/j.diin.2016.01.003},
  doi          = {10.1016/J.DIIN.2016.01.003},
  bibsource    = {dblp computer science bibliography, https://dblp.org}
}

@article{DBLP:journals/di/VomelF12,
  author       = {Stefan V{\"{o}}mel and
                  Felix C. Freiling},
  title        = {Correctness, atomicity, and integrity: Defining criteria for forensically-sound
                  memory acquisition},
  journal      = {Digit. Investig.},
  volume       = {9},
  number       = {2},
  pages        = {125--137},
  year         = {2012},
  url          = {https://doi.org/10.1016/j.diin.2012.04.005},
  doi          = {10.1016/J.DIIN.2012.04.005},
  bibsource    = {dblp computer science bibliography, https://dblp.org}
}

@article{DBLP:journals/di/VomelS13,
  author       = {Stefan V{\"{o}}mel and
                  Johannes St{\"{u}}ttgen},
  title        = {An evaluation platform for forensic memory acquisition software},
  journal      = {Digit. Investig.},
  volume       = {10},
  number       = {Supplement},
  pages        = {S30--S40},
  year         = {2013},
  url          = {https://doi.org/10.1016/j.diin.2013.06.004},
  doi          = {10.1016/J.DIIN.2013.06.004},
  bibsource    = {dblp computer science bibliography, https://dblp.org}
}

@article{DBLP:journals/corr/abs-2503-15065,
  author       = {Andrea Oliveri and
                  Davide Balzarotti},
  title        = {A Comprehensive Quantification of Inconsistencies in Memory Dumps},
  journal      = {CoRR},
  volume       = {abs/2503.15065},
  year         = {2025},
  url          = {https://doi.org/10.48550/arXiv.2503.15065},
  doi          = {10.48550/ARXIV.2503.15065},
  eprinttype    = {arXiv},
  eprint       = {2503.15065},
  bibsource    = {dblp computer science bibliography, https://dblp.org}
}

@article{DBLP:journals/cacm/HaldermanSHCPCFAF09,
  author       = {J. Alex Halderman and
                  Seth D. Schoen and
                  Nadia Heninger and
                  William Clarkson and
                  William Paul and
                  Joseph A. Calandrino and
                  Ariel J. Feldman and
                  Jacob Appelbaum and
                  Edward W. Felten},
  title        = {Lest we remember: cold-boot attacks on encryption keys},
  journal      = {Commun. {ACM}},
  volume       = {52},
  number       = {5},
  pages        = {91--98},
  year         = {2009},
  url          = {https://doi.org/10.1145/1506409.1506429},
  doi          = {10.1145/1506409.1506429},
  bibsource    = {dblp computer science bibliography, https://dblp.org}
}

@conference{Becher:2005:FW,
    author = {Michael Becher and Maximillian Dornseif and Christian N. Klein},
    booktitle = {Presentation at CanSecWest Applied Security Conference},
    title = {FireWire: All your memory are belong to us},
    year = 2005
}

@article{DBLP:journals/tissec/OttmannBF24,
  author       = {Jenny Ottmann and
                  Frank Breitinger and
                  Felix C. Freiling},
  title        = {An Experimental Assessment of Inconsistencies in Memory Forensics},
  journal      = {{ACM} Trans. Priv. Secur.},
  volume       = {27},
  number       = {1},
  pages        = {2:1--2:29},
  year         = {2024},
  url          = {https://doi.org/10.1145/3628600},
  doi          = {10.1145/3628600},
  bibsource    = {dblp computer science bibliography, https://dblp.org}
}

@article{DBLP:journals/dtrap/RzepkaOFB24,
  author       = {Lisa Rzepka and
                  Jenny Ottmann and
                  Felix C. Freiling and
                  Harald Baier},
  title        = {Causal Inconsistencies Are Normal in Windows Memory Dumps (Too)},
  journal      = {{DTRAP}},
  volume       = {5},
  number       = {3},
  pages        = {31:1--31:20},
  year         = {2024},
  url          = {https://doi.org/10.1145/3680293},
  doi          = {10.1145/3680293},
  bibsource    = {dblp computer science bibliography, https://dblp.org}
}

@article{DBLP:journals/corr/abs-2505-15921,
  author       = {Jenny Ottmann and
                  Frank Breitinger and
                  Felix C. Freiling},
  title        = {Defining Atomicity (and Integrity) for Snapshots of Storage in Forensic
                  Computing},
  journal      = {CoRR},
  volume       = {abs/2505.15921},
  year         = {2025},
  url          = {https://doi.org/10.48550/arXiv.2505.15921},
  doi          = {10.48550/ARXIV.2505.15921},
  eprinttype    = {arXiv},
  eprint       = {2505.15921},
  bibsource    = {dblp computer science bibliography, https://dblp.org}
}

@article{DBLP:journals/tissec/PaganiFB19,
  author       = {Fabio Pagani and
                  Oleksii Fedorov and
                  Davide Balzarotti},
  title        = {Introducing the Temporal Dimension to Memory Forensics},
  journal      = {{ACM} Trans. Priv. Secur.},
  volume       = {22},
  number       = {2},
  pages        = {9:1--9:21},
  year         = {2019},
  url          = {https://doi.org/10.1145/3310355},
  doi          = {10.1145/3310355},
  bibsource    = {dblp computer science bibliography, https://dblp.org}
}

@article{DBLP:journals/di/StuttgenC14,
  author       = {Johannes St{\"{u}}ttgen and
                  Michael Cohen},
  title        = {Robust Linux memory acquisition with minimal target impact},
  journal      = {Digit. Investig.},
  volume       = {11},
  number       = {Supplement 1},
  pages        = {S112--S119},
  year         = {2014},
  url          = {https://doi.org/10.1016/j.diin.2014.03.014},
  doi          = {10.1016/J.DIIN.2014.03.014},
  bibsource    = {dblp computer science bibliography, https://dblp.org}
}

@article{DBLP:journals/di/Schatz07,
  author       = {Bradley L. Schatz},
  title        = {BodySnatcher: Towards reliable volatile memory acquisition by software},
  journal      = {Digit. Investig.},
  volume       = {4},
  number       = {Supplement},
  pages        = {126--134},
  year         = {2007},
  url          = {https://doi.org/10.1016/j.diin.2007.06.009},
  doi          = {10.1016/J.DIIN.2007.06.009},
  bibsource    = {dblp computer science bibliography, https://dblp.org}
}

@article{DBLP:journals/di/RzepkaOSFB25,
  author       = {Lisa Rzepka and
                  Jenny Ottmann and
                  Radina Stoykova and
                  Felix C. Freiling and
                  Harald Baier},
  title        = {A scenario-based quality assessment of memory acquisition tools and
                  its investigative implications},
  journal      = {Digit. Investig.},
  volume       = {52},
  number       = {Supplement},
  pages        = {301868},
  year         = {2025},
  url          = {https://doi.org/10.1016/j.fsidi.2025.301868},
  doi          = {10.1016/J.FSIDI.2025.301868},
  bibsource    = {dblp computer science bibliography, https://dblp.org}
}

@inproceedings{DBLP:conf/acsac/Dolan-GavittHHL15,
  author       = {Brendan Dolan{-}Gavitt and
                  Josh Hodosh and
                  Patrick Hulin and
                  Tim Leek and
                  Ryan Whelan},
  editor       = {Jeffrey Todd McDonald and
                  Mila Dalla Preda and
                  Natalia Stakhanova},
  title        = {Repeatable Reverse Engineering with {PANDA}},
  booktitle    = {Proceedings of the 5th Program Protection and Reverse Engineering
                  Workshop, PPREW@ACSAC, Los Angeles, CA, USA, December 8, 2015},
  pages        = {4:1--4:11},
  publisher    = {{ACM}},
  year         = {2015},
  url          = {https://doi.org/10.1145/2843859.2843867},
  doi          = {10.1145/2843859.2843867},
  bibsource    = {dblp computer science bibliography, https://dblp.org}
}

@article{DBLP:journals/di/CaseR17,
  author       = {Andrew Case and
                  Golden G. {Richard III}},
  title        = {Memory forensics: The path forward},
  journal      = {Digit. Investig.},
  volume       = {20},
  pages        = {23--33},
  year         = {2017},
  url          = {https://doi.org/10.1016/j.diin.2016.12.004},
  doi          = {10.1016/J.DIIN.2016.12.004},
  bibsource    = {dblp computer science bibliography, https://dblp.org}
}

@online{ERNW,
  author =    {Federal Office for Information Security},
  title =  {Work Package 6: Virtual Secure
Mode},
  year = 2018,
  url =    {https://www.bsi.bund.de/SharedDocs/Downloads/DE/BSI/Cyber-Sicherheit/SiSyPHus/Workpackage6_Virtual_Secure_Mode.pdf?__blob=publicationFile&v=1},
  lastaccessed = {April 27, 2026}
  }

\end{document}